\documentclass[11pt,a4paper]{article}
\usepackage[margin=2.2cm]{geometry}
\usepackage{amsmath,amssymb}
\usepackage{graphicx}
\usepackage{booktabs}
\usepackage{array}
\usepackage{xcolor}
\usepackage{float}
\usepackage[font=small,labelfont=bf]{caption}
\usepackage[colorlinks=true,linkcolor=blue!50!black,urlcolor=blue!50!black,citecolor=blue!50!black]{hyperref}

\graphicspath{{figures/}}

\newcommand{\Om}{\Omega}
\newcommand{\fL}{f_L}
\newcommand{\ket}[1]{\lvert #1\rangle}
\newcommand{\bra}[1]{\langle #1\rvert}

\newcommand{\dd}{\mathrm{d}}
\newcommand{\bB}{\mathbf B}
\newcommand{\bk}{\mathbf k}
\newcommand{\bv}{\mathbf v}
\newcommand{\eps}{\boldsymbol\varepsilon}

\title{Creation and detection of higher-order coherences in
$^{87}$Rb by optical rotation in an unshielded cell\\[6pt]
}
\author{A. Mozers, J. Birznieks, L. Mikelsons, D. Jermacane, F. Gahbauer, M. Auzinsh\\
Laser Centre, University of Latvia\\[4pt]
}
\date{28 December 2026}

\begin{document}
\maketitle

\begin{abstract}
We present measurements of optical rotation signals that reflect coherences built up by pumping the $^{87}$Rb D$_1$ line in an anti-relaxation-coated, unshielded cell with a sequence of pulses at twice or four times the Larmor frequency. The optical rotation signals contain components at twice and four times the Larmor frequency, which represent $\Delta m =2$ (quadrupole) and $\Delta m=4$ (hexadecapole) coherences. We investigate the creation of the hexadecapole moment through a series of measurements using pump pulses at twice and at four times the Larmor frequency. The latter suppresses the buildup of the quadrupole moment and allows us to distinguish whether the hexadecapole moment ($\Delta m=4$ coherence) is created by two successive photon interactions in a single pass of the atom through the pump beam, or promoted from a quadrupole moment ($\Delta m=2$ coherence) that the atom already carries. The results show that a part of the hexadecapole moment depends on the quadrupole moment that the atoms carry, as promotion requires, although promotion itself could not be confirmed unambiguously. We compare the experimental results with a detailed numerical model. We find that the model describes relaxation-related phenomena reasonably well, but underestimates the part of the hexadecapole moment that depends on the stored quadrupole moment; in the model, the pump saturates the atoms within a single pass through the beam. We present estimates of the sensitivity of a magnetometer based on this method. The quadrupole signal is more sensitive, but subject to a significant heading error caused by the nonlinear Zeeman effect, whereas the hexadecapole signal is free of this error. 
\end{abstract}

\section{Introduction}
\subsection{Review of the literature}
Atomic coherences in the ground states of alkali-metal atoms permit creation and manipulation of atomic states, including the creation of quantum states that are very sensitive to external fields~\cite{Happer:1972,Budker:2002}. Well known applications include electromagnetically induced transparency~\cite{Fleischhauer:2005} and slow light~\cite{Hau:1999,Budker:1999}. Long-lived coherences are essential for technologies such as quantum memories and interfaces between light and atoms~\cite{Lukin:2003,Hammerer:2010}. Their sensitivity to external influences, including magnetic and electric fields, while a disadvantage for storing and processing quantum information, creates opportunities for sensitive quantum sensors, and coherent effects have been used widely in various schemes for measuring magnetic~\cite{Budker:2002,Budker:2007} and electric~\cite{Auzinsh:2006,Auzinsh:2007,Sedlacek:2012} fields.

When an atomic system with ground-state angular momentum $F$ is excited by a single photon linearly polarized perpendicular to the quantization axis, standard selection rules foresee coherences only between ground-state angular momentum magnetic $m_F$ sublevels $\Delta m=2$, which follows from the decomposition of the linearly polarized radiation into circularly polarized components that carry angular momentum projection $\pm 1$. Higher-order coherences ($\Delta m=4$) can be created by exciting an atom 
that already contains $\Delta m=2$ coherences with an additional photon. 
If an atomic state is described by a density matrix and this matrix is expanded in multipole moments, these coherences are described by multipole moments of rank $\kappa=4$, which is a hexadecapole moment~\cite{Auzinsh:2010}. 
Hexadecapole moments were predicted to appear as beats
at 4 times the Larmor frequency ($4\fL$) in K$_2$
fluorescence~\cite{Auzinsh:1986}. The beat frequency is also related to the symmetry of the angular momentum distribution: $\Delta m=2$ coherences have 2-fold symmetry, whereas $\Delta m=4$ coherences have 4-fold symmetry with respect to the $z$-axis. The Larmor rotation of the angular momentum distributions connects the symmetry and the beat frequency.
For the atomic $^{87}$Rb ground state with total angular momentum $F=2$ in a magnetic field, only magnetic sublevels with $m=\pm2$ are not mixed, and their energies depend linearly on the external magnetic field. 
As a result, the $\Delta m=4$ coherence between them is unaffected by the nonlinear Zeeman effect
(NLZ)~\cite{Alexandrov:1997,Alexandrov:2000,Okunevich:2001,Yashchuk:2003}.
Yashchuk et al.\ showed that the ground-state hexadecapole moment of $^{87}$Rb can be
addressed selectively through optical rotation at $4\fL$ of the linearly polarized probe beam and pointed out its potential for magnetometry~\cite{Yashchuk:2003};
a measurement at $4\fL$ would give scalar magnetic fields that are not subject to the heading error introduced by the NLZ. In brief, the NLZ introduces different precession frequencies for different coherences between different magnetic sublevel pairs, and when the polarization vector of the pumping light changes with respect to the magnetic field direction, the weighting of these frequencies changes, and thus the reported magnetic field.  In a single beam, the quadrupole and hexadecapole signals were found to grow as the second and the fourth power of the light intensity, since the same beam also probes~\cite{Yashchuk:2003}. With separate pump and probe beams, the quadrupole signal was shown to grow linearly in pump power at low power, whereas the hexadecapole signal was consistent with quadratic growth, as expected for a process that requires two successive photon interactions~\cite{Pustelny:2006}. Since creating the hexadecapole moment at $4\fL$ requires both interactions to take place within a single passage through the pump beam, it is inefficient, and pulsed pumping at $2\fL$ was proposed as a way to create a reservoir of atoms with $\Delta m=2$ coherences that can be promoted to a
hexadecapole moment by an interaction during a later pulse~\cite{Pustelny:2006,Acosta:2008}. This process would be more 
efficient, since the promotion step requires only one further interaction and is proportional to the population of atoms with $\Delta m=2$, which can be built up over hundreds of pulses in an anti-relaxation coated cell. As an efficient implementation,
Acosta et al.\ pumped at $2\fL$ with a phase flip of $\pi$ radians to suppress the quadrupole signal while measuring the hexadecapole, and showed that the hexadecapole signal at a field of 51~$\mu$T is free of the beats caused by NLZ~\cite{Acosta:2008}. 
They also noted that a large quadrupole signal can produce a false signal at $4\fL$ through nonlinearities in the detection~\cite{Acosta:2008,Series:1966}. 
Since then, other methods have been investigated for addressing heading
errors~\cite{Bao:2018,Lee:2021,Zhang:2023,Kiehl:2024},
and the dependence of the hexadecapole signal on pump power and pumping scheme has not been studied quantitatively.

\subsection{This work}
In this work, we study the nonlinear interactions involving two photons that create these higher-order coherences in more detail. In the pumping scheme of Acosta \textit{et al.}~\cite{Acosta:2008}, a
$\Delta m=4$ coherence can arise in two ways.  We define a process of \emph{direct creation}, where both photon interactions take place during one passage of the atom through the pump beam. In \emph{promotion}, one
passage leaves the atom with a $\Delta m=2$ coherence, the atom keeps this
coherence while it moves through the part of the anti-relaxation-coated cell that is not illuminated by the pump, and a later
passage raises it to $\Delta m=4$. Direct creation is of second order in
the intensity of the pulses that the atom meets in one passage, so it is
efficient only if a single passage acts strongly on the atom. 

Promotion
needs only a weak action per passage, but it needs a store of atoms that
keep their $\Delta m=2$ coherence from one passage to the next. The two
cases can be distinguished through their different experimental signatures. Pumping at twice the Larmor
frequency ($2\fL$) builds up the stored quadrupole, pumping at four times
the Larmor frequency ($4\fL$) creates quadrupole successively at different phases which do not build up a store of quadrupole, 
and so the ratio $R$ of the
hexadecapole amplitudes that the two pulse trains leave behind, and the
phase between these two hexadecapole signals, indicate which process was dominant. 

A phase flip of the
$2\fL$ train reverses the stored quadrupole, and the hexadecapole amplitude
as a function of the length of the flip measures how much of it depends on
the stored quadrupole. We have performed such an experimental study and supplemented it with a detailed numerical model, which solves the time-dependent optical Bloch equations~\cite{Auzinsh:2010} under periodic excitation by a pump laser and continuous observation of the rotation signal using a probe laser of arbitrary strength, without a weak-probe approximation. The model uses a multi-region approach for the parts of the cell that are exposed to light and those that are dark. The beam profile, both spatial and temporal, is modelled in detail as well as Doppler broadening.

Our study will help  to optimize the creation of higher-order coherences and improve the sensitivity of magnetometers based on this method. Unlike the work of Acosta et al.~\cite{Acosta:2008}, our study is performed in an environment unshielded from stray fields, which would be more relevant to some potential applications such as magnetic-field navigation~\cite{Canciani:2016}
and magnetic-anomaly detection~\cite{Sheinker:2009} in various environments. The unshielded
environment, of course, is subject to magnetic field gradients, and, thus, suffers from a more rapid relaxation. Nevertheless, we find that the NLZ-free hexadecapole signal can be extracted from the free-induction decay without suppressing the dominating quadrupole signal through a phase flip. Being able to dispense with the phase flip greatly simplifies the measurement technique. 

\section{Theoretical description}
\subsection{System}
\begin{figure}[H]
\centering\includegraphics[width=\textwidth]{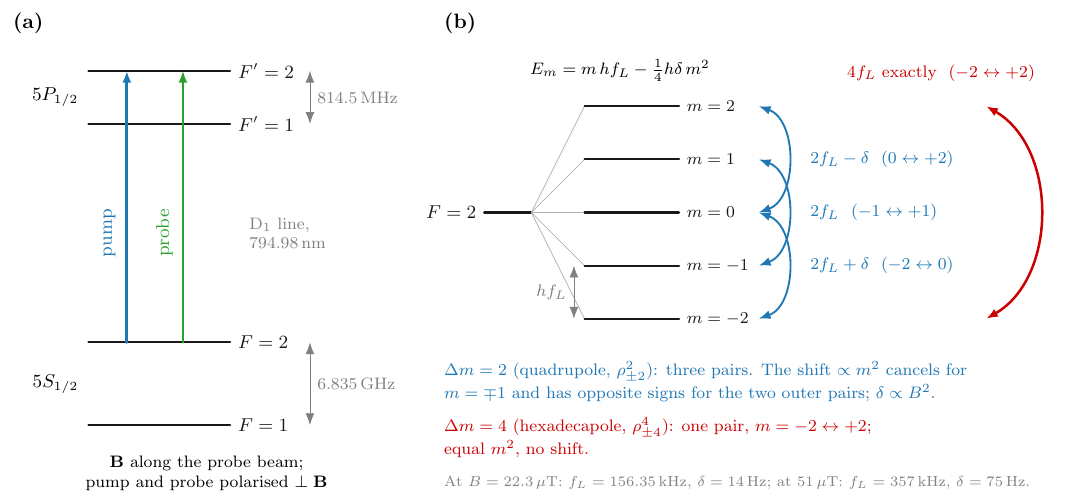}
\caption{(a) Level Diagram. Pump and probe were tuned to the $F=2 \longrightarrow F'=2$ transition of the $^{87}\mathrm{Rb} \, D_1$ line. 
(b) The Zeeman sublevels of $F=2$ and the coherences between them. The
nonlinear Zeeman shift is proportional to $m^2$. It shifts the $\Delta m=2$
coherences (quadrupole) of the pairs $m=-2,0$ and $m=0,+2$ by $+\delta$ and
$-\delta$, and leaves the pair $m=-1,+1$ and the $\Delta m=4$ coherence
(hexadecapole) between $m=-2$ and $m=+2$ unshifted.}
\label{fig:level_diagram}
\end{figure}

We study the $F=2 \longrightarrow F'=2$ system of the $^{87}\mathrm{Rb}$ D$_1$ line, shown in Fig.~\ref{fig:level_diagram}(a). Pump and probe are tuned to this line. The transition is not closed, and so atoms after every excitation spontaneously relax to both the $F=2$ and $F=1$ ground-state levels. The $F=2$ level is never emptied, however, as the $F=1$ atoms will eventually relax at the walls and re-enter the beam. Fig.~\ref{fig:level_diagram}(b) shows the Zeeman sublevels of $F=2$. To
second order in the magnetic field $B$ their energies are
\begin{equation}\label{eq:nlz}
E_m=m\,h\fL-\tfrac14\,h\,\delta\,m^2,\qquad \delta=\frac{4\fL^2}{\Delta_{\rm hfs}},
\end{equation}
where $\Delta_{\rm hfs}=6.835$\,GHz is the hyperfine splitting of the ground
state~\cite{Steck:Rb87}. The second term is the nonlinear Zeeman effect
(NLZ); it grows as $B^2$, and $\delta$ is 14\,Hz in our field of 22\,$\mu$T
and 75\,Hz at 51\,$\mu$T. A coherence between two sublevels oscillates at
their energy difference divided by $h$, and the term in $m^2$ drops out of
this difference when the two sublevels have the same $|m|$. The three
$\Delta m=2$ coherences therefore oscillate at three frequencies: at $2\fL$
for the pair $m=-1,+1$, at $2\fL+\delta$ for the pair $m=-2,0$, and at
$2\fL-\delta$ for the pair $m=0,+2$. The two shifts are equal and opposite
because each of these pairs joins the sublevel $m=0$ to a sublevel with
$|m|=2$, once from below and once from above. The quadrupole signal is the
sum of the three lines. Where they are not resolved, a magnetometer reads
their weighted mean, and the weights depend on how the light is oriented
with respect to the field: any circular component of the light favours the
sublevels of one sign of $m$, by an amount that changes with the angle
between the beam and the field. The reading then changes when the sensor is
turned in a field of constant magnitude, which is the heading error. The
$\Delta m=4$ coherence has a single pair, $m=-2,+2$, with equal $m^2$. The
energies of these two sublevels are linear in $B$ to all orders, so that
this coherence oscillates at exactly $4\fL$ at every orientation. 

The numerical model is based on the Optical Bloch equations~\cite{Auzinsh:2010,Blushs:2004}, which govern the evolution of the density matrix $\rho$ under the action of a Hamiltonian $\hat{H}$ and a relaxation operator $\hat{R}$, schematically represented as:
\begin{equation}\label{EOM}
\dot{\rho}=[\hat{H},\rho] + \hat{R}.
\end{equation}
To model accurately our experiment, we must consider that there are multiple regions: the region where the atoms experience the action of the pump beam, the region where the atoms experience the action of the probe beam, and the dark region, where there is no laser light. Because the laser beams are not uniform, each beam is further subdivided in two ways. Across its Gaussian profile, a beam is divided into classes of the impact parameter $b$ at which the straight path of an atom passes the beam axis; we call these classes chords. Concentric rings would be the more familiar choice, but an atom on a straight path crosses several rings one after another, so rings must exchange atoms with each other. A chord is the atom's whole passage through the beam, so every region exchanges atoms only with the dark region. Along its path, the probe beam is in addition divided into $K$ slabs of equal length, so that its attenuation in the vapour is followed. The regions and their parameters are defined in Sec.~\ref{sec:regions}. The excitation is time-dependent, and the pulses are not perfectly square because of the bandwidth of the electronics, and so these effects have been modelled as well.

The Hamiltonian must include the Hamiltonian of the bare atom, its interaction with the magnetic field, and the interaction with the radiation fields. We use the rotating-wave approximation. 

Many relaxation processes are involved: there is spontaneous emission, including coherence transfer, from the excited state to the ground state, relaxation due to wall collisions, dephasing due to the magnetic field gradient, and phase diffusion attributed to the laser spectral linewidth. Moreover, atoms move between regions without changing their states~\cite{Budker:1998,Klein:2011}. 

All of the above mentioned effects are included in the equations that follow, starting with the components and building to the Master Equation. The entire scheme is represented in the block diagram of Fig.~\ref{fig:star} and the constants used are given in Table~\ref{tab:num}. 

\subsection{Hamiltonian}
The Hamiltonian of the atom has three parts. The first is the hyperfine
interaction $A\,\mathbf I\!\cdot\!\mathbf J$ of the nuclear spin $\mathbf I$
with the angular momentum $\mathbf J$ of the electron, which splits each of
the states $5S_{1/2}$ and $5P_{1/2}$ into levels of total angular momentum
$F$~\cite{Arimondo:1977,Steck:Rb87}. The second is the interaction with the
magnetic field $\bB$, and the third the interaction with the light, whose
strength is given by the Rabi frequency $\Om$. In the frame that rotates
with the light, the Hamiltonian is
\begin{equation}\label{eq:H}
H_r=H_g+H_e+\hbar\Delta\sum_{e}\ket{e}\bra{e}
-\frac{\hbar\Om}{2}\Big(\sum_{e,g}\bra{e}\hat{\mathbf d}\cdot\eps\ket{g}\,\ket{e}\bra{g}+\text{h.c.}\Big),
\end{equation}
\noindent where each of the two states has its own hyperfine and Zeeman terms,
\begin{equation}\label{eq:Hge}
H_s=A_s\,\mathbf I\!\cdot\!\mathbf J+\mu_B\,\bB\cdot\big(g_J^{(s)}\mathbf J+g_I\mathbf I\big),
\qquad s=g\ (5S_{1/2}),\ e\ (5P_{1/2}).
\end{equation}
The Land\'e factors are $g_J^{(g)}=2.0023$ and $g_J^{(e)}=0.666$, and the
nuclear factor $g_I=-0.000995$ is the same in both
states~\cite{Steck:Rb87}. $\ket{g}$ and $\ket{e}$ denote the sublevels of
$5S_{1/2}$ and of $5P_{1/2}$, and we abbreviate the sum over the excited
sublevels in Eq.~\eqref{eq:H} as $P_e=\sum_e\ket{e}\bra{e}$. The term with $\Delta$ shifts all excited
sublevels by the detuning $\Delta=\omega_0-\omega_{\rm laser}$ of the field
from the $F=2\to F'$ reference line at zero field ($\Delta>0$ red), as the
frame rotating with the light requires, and $\eps$ is the (complex, unit)
polarisation. The dipole
operator is in units of the reduced element $d_{\rm red}=\langle J'\|d\|J\rangle$
(Wigner--Eckart, Edmonds convention; the nuclear spin is a spectator)~\cite{Edmonds:1957,Varshalovich:1988}:
\begin{align}
\bra{J'm'}\hat d_q\ket{Jm}&=(-1)^{J'-m'}\begin{pmatrix}J'&1&J\\-m'&q&m\end{pmatrix},\label{eq:dipole}\\
\hat{\mathbf d}\cdot\eps&=\sum_{q=-1}^{1}(-1)^q\,\hat d_q\,\varepsilon_{-q},\qquad
\varepsilon_{\pm1}=\mp\frac{\varepsilon_x\pm i\varepsilon_y}{\sqrt2},\quad\varepsilon_0=\varepsilon_z,\label{eq:pol}
\end{align}
Equation~\eqref{eq:dipole} is the Wigner--Eckart theorem in the uncoupled basis $\ket{m_I m_J}$, in which the hyperfine, Zeeman and dipole operators are built. All operators are then transformed to the coupled basis $\ket{Fm}$ with the Clebsch--Gordan coefficients $\langle I m_I\,J m_J|Fm\rangle$, and the density matrix is propagated in that basis, in which the hyperfine levels are labelled and the secular approximation of the next section is made. The Zeeman term is kept in full, so that the mixing of the hyperfine levels by the magnetic field, and with it the nonlinear Zeeman effect, is included exactly.
The Rabi frequency $\Omega$ is defined by the coupling $V_{eg}=-(\hbar\Om/2)\bra{e}\hat{\mathbf d}\cdot\eps\ket{g}$.

\subsection{Relaxation}
Spontaneous decay with coherence transfer is described using jump operators in the Lindblad form ($L_q=\hat d_q^{\dagger}$)~\cite{Lindblad:1976,Gorini:1976}:
\begin{equation}\label{eq:decay}
\mathcal D[\rho]=\frac{1}{n_d}\sum_{q=-1}^{1}L_q\rho L_q^{\dagger}-\frac12\{P_e,\rho\},\qquad
n_d=\sum_{g,q}|\bra{g}\hat d_q\ket{e}|^2=\frac{1}{2J'+1}=\frac12 ,
\end{equation}
with the secular approximation, i.e.,  no transfer into $F=1\leftrightarrow F=2$ ground coherences and none out of $F'=1\leftrightarrow F'=2$ excited
coherences (both oscillate at a hyperfine frequency $\gg\Gamma$). Every excited sublevel decays at the same total rate $\Gamma$: the partial rates to the individual ground sublevels differ, but their sum $n_d$ is the same for every excited sublevel and is divided out in Eq.~\eqref{eq:decay}.

The cell walls are coated with paraffin, which dramatically reduces the relaxation of the atomic polarisation in collisions with the walls~\cite{Bouchiat:1966,Graf:2005}. One rate is used for all coherences, and it resets the atoms to the isotropic ground state:
\begin{equation}\label{eq:wall}
\rho_{\rm iso}=\frac{P_g}{(2I+1)(2J+1)}=\frac{P_g}{8}.
\end{equation}

The cell is not contained in a shielded environment. Only a single compensation coil is used, and so a substantial field gradient remains, which causes dephasing. In the eigenbasis of $\mathbf F\cdot\hat\bB$ within
each ground hyperfine level, it is given by:
\begin{equation}\label{eq:gradient}
\big(\mathcal L_B[\rho]\big)_{mm'}=-\gamma_B\,|m-m'|\,\rho_{mm'}
\qquad(\text{so }\Delta m=2\text{ at }2\gamma_B,\ \Delta m=4\text{ at }4\gamma_B),
\end{equation}
which is the exponential decay that a Lorentzian spread of the field magnitude gives after motional averaging; populations and optical coherences are not touched by this dephasing. The wall relaxation acts on all coherences at the same rate; the different decay times of the $2\fL$ and $4\fL$ signals come from the field gradient, which dephases the $\Delta m=4$ coherence twice as fast as the $\Delta m=2$ coherences, and to a lesser degree from the probe light.

Laser linewidth leads to Lorentzian phase diffusion with a FWHM $\gamma_{\rm opt}/2\pi$:
\begin{equation}\label{eq:linewidth}
\big(\mathcal L_{\rm las}[\rho]\big)_{ge}=-\frac{\gamma_{\rm opt}}{2}\,\rho_{ge}
\qquad(\text{optical coherences only}
)
\end{equation}
In our experiment, the linewidths of the pump ($\sim$50\,kHz) and probe (100\,kHz--1\,MHz) lasers are small compared with the natural linewidth $\Gamma/2\pi=5.7$\,MHz, and $\gamma_{\rm opt}$ is set to zero. 

\subsection{Atom exchange between regions}
The rate at which atoms in region $r$ are replaced by atoms
from region $s$ is given by $\gamma_{rs}$. Each $\rho_r$ describes one atom of region $r$ and has unit trace, however the atom is distributed over its sublevels. The number of atoms in a region, $N_r$, is fixed by the geometry (the volume fraction of the region times the weight of its velocity class), because the light changes the internal state of the atoms and not the density of the vapour. The exchange therefore leaves every trace unchanged, and the total number of atoms is conserved if
$N_r\gamma_{rs}=N_s\gamma_{sr}$. For velocity class $i$ (weight $w_i$) of a beam
of volume fraction $f$ and transit rate $\gamma$, embedded in the reservoir of
volume fraction $f_{\rm hub}=1-\sum_{\rm beams}f$,
\begin{equation}\label{eq:exchange}
\gamma_{i\leftarrow{\rm hub}}=\gamma=\frac{\bar v}{d},\qquad
\gamma_{{\rm hub}\leftarrow i}=\gamma\,\frac{f\,w_i}{f_{\rm hub}},\qquad
\bar v=\sqrt{\frac{8k_BT}{\pi m}} .
\end{equation}
Here $\bar v$ is the mean speed in three dimensions, and $\bar v/d$ is the rate at which atoms leave a cylinder of diameter $d$ through its surface; the motion projected onto the plane perpendicular to the beam gives the same rate.
The exchange carries ground--ground and excited--excited elements between
regions in different rotating frames; optical coherences (lifetime $2/\Gamma=55$\,ns) are not carried between them. Between a beam and the reservoir, which has no field, they are carried as well; this is of no consequence, because they decay long before the atom meets another beam.

\subsection{Master equation of one region}
The preceding elements are now combined into a Master equation of one region. 
Each atom is in one region $r$: the reservoir, or one velocity class of one
chord of a beam. A chord is the class of atoms that cross the beam on
straight paths at a given distance from its axis (Sec.~\ref{sec:regions}); it
describes the transit of the atoms through the beam, and is not to be
confused with a slab, which is a section of the probe beam along its length.
The density matrix $\rho_r$ of the atoms in region $r$ obeys, in the rotating
frame of that region's field,
\begin{equation}\label{eq:master}
\dot\rho_r=-\frac{i}{\hbar}[H_r,\rho_r]+\Gamma\,\mathcal D[\rho_r]
-\gamma_w\rho_r+\gamma_w\rho_{\rm iso}
+\mathcal L_B[\rho_r]+\mathcal L_{\rm las}[\rho_r]
+\sum_{s}\gamma_{rs}\,(\rho_s-\rho_r).
\end{equation}
Each $\rho_r$ is normalised to unit trace (per-atom quantities); the terms are
Eqs.~\eqref{eq:H}--\eqref{eq:exchange}. 

\subsection{Velocity classes}
The atoms in a beam are divided into velocity classes according to the component of their velocity along the beam, which determines their Doppler shift.
For a beam with wavevector $\bk$ and laser detuning $\Delta$, class $i$ has
\begin{equation}\label{eq:doppler}
u_i=\bk\cdot\bv_i,\qquad \Delta_i=\Delta+u_i,\qquad
w_i\propto \delta u_i\,\exp\!\Big(-\frac{u_i^2}{2\sigma_D^2}\Big),\quad
\sigma_D=k\sqrt{\frac{k_BT}{m}},\qquad\sum_i w_i=1,
\end{equation}
on a grid with step $0.5\,\Gamma$ within $\pm12\,\Gamma$ of every line an $F=2$
atom can reach and $4\,\Gamma$ elsewhere out to $\pm4\sigma_D$ ($\delta u_i$ the
trapezoid weight). Only the velocity component along the beam enters the Doppler shift. In thermal equilibrium it is statistically independent of the two components perpendicular to the beam, which determine the transit (Sec.~\ref{sec:regions}); all velocity classes of a beam therefore have the same transit rate $\gamma$. The reservoir has no velocity classes: the model assumes that collisions with the wall randomise the velocity before an atom returns to a beam, so that it enters class $i$ with probability $w_i$.

\begin{figure}[H]
\centering
\includegraphics[width=\textwidth]{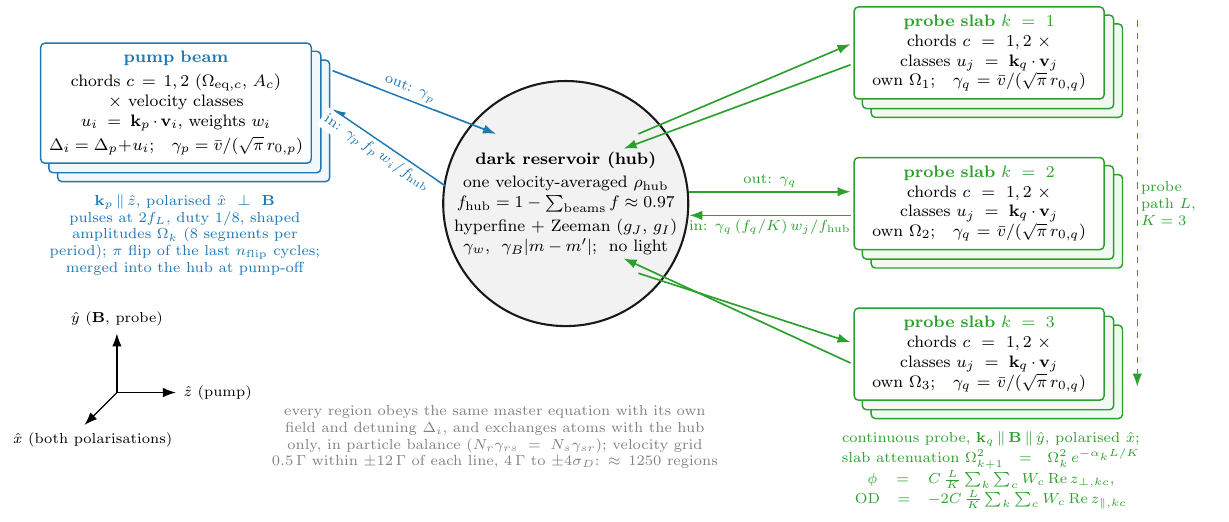}
\caption{
Structure of the numerical model.
}
\label{fig:star}
\end{figure}

\subsection{Regions of a Gaussian beam}\label{sec:regions}
For a beam with the intensity profile $I(r)=I_0\,e^{-2r^2/r_0^2}$, an atom that crosses at impact parameter $b$ with speed $v$ sees
\begin{equation}\label{eq:chord}
\Om(t)=\Om_b\,e^{-v^2t^2/r_0^2},\qquad \Om_b=\Om_0\,e^{-b^2/r_0^2},
\end{equation}
which is replaced by the flat pulse with the same $\int\Om^2\dd t$ (pumping) and $\int\Om^4\dd t$ (saturation):
\begin{equation}\label{eq:chordeq}
\Om_{\rm eq}=\frac{\Om_b}{2^{1/4}},\qquad
\tau=\frac{\sqrt\pi\,r_0}{v}\ \Rightarrow\ \gamma=\frac{\bar v}{\sqrt\pi\,r_0}.
\end{equation}
The model uses for $\bar v$ the mean speed in three dimensions. For the passage through a Gaussian beam the speed that applies is the mean speed in the plane perpendicular to the beam, $(\pi/4)\,\bar v$, so that the passages of the model are 27\,\% too frequent. With the in-plane speed, the amplitudes of the model are lower by a quarter to a half, and the ratio $R$ changes from 0.40 to 0.37 at 8.5\,mW and from 0.08 to 0.05 at 0.3\,mW; none of the conclusions depends on this choice.
Chord class $c$ covers the impact parameters $b_1<|b|<b_2$ and uses the mean of $\Om_b^2$ over this interval. Its effective area is $A_c=2(b_2-b_1)\sqrt\pi\,r_0$, and its volume fraction is $A_c\ell/V$ for a beam path $\ell$ in a cell of volume $V$. A balanced polarimeter measures the power-weighted rotation, so that class $c$ enters the probe signal with the weight
\begin{equation}\label{eq:chordweight}
W_c=\frac{A_c\,\Om_{{\rm eq},c}^2}{\sum_{c'}A_{c'}\Om_{{\rm eq},c'}^2}.
\end{equation}
In our model each beam has two chord classes, $0<|b|<0.9\,r_0$ and $0.9\,r_0<|b|<1.8\,r_0$, and the probe beam is divided along its 75\,mm path into $K=3$ slabs, each with both chord classes (Fig.~\ref{fig:star}). The Rabi frequency of each slab can follow the intensity transmitted by the slabs before it; in the runs of this work, with an optical depth of 0.04, all slabs carry the same Rabi frequency, which differs from the attenuated one by less than 2\,\%. Every chord class of every slab carries its own set of velocity classes.

The reduced dipole element follows from the decay rate of the D$_1$ line, so that the coupling and the decay of the model are mutually consistent. With the matrix elements of Eq.~\eqref{eq:dipole}, the sum over the decay channels of an excited sublevel is $n_d=1/(2J'+1)$, and
\begin{equation}\label{eq:R}
\Gamma=\frac{\omega^3}{3\pi\varepsilon_0\hbar c^3}\,\frac{d_{\rm red}^2}{2J'+1}
\quad\Rightarrow\quad d_{\rm red}=3.588\times10^{-29}\ \text{C\,m}.
\end{equation}
The Rabi frequency of a field of amplitude $E_0$ is $\Om=d_{\rm red}E_0/\hbar$. The value of a reduced matrix element depends on the convention in which the Wigner--Eckart theorem is written. In the convention of Steck~\cite{Steck:Rb87} the decay rate is $\Gamma=\omega^3(2J+1)\,|\langle J\|er\|J'\rangle|^2/[3\pi\varepsilon_0\hbar c^3(2J'+1)]$, so that $d_{\rm red}=\sqrt{2J+1}\,\langle J\|er\|J'\rangle=\sqrt2\times2.537\times10^{-29}$\,C\,m. The matrix elements between sublevels, and with them all results, are the same in either convention.

\begin{table}[H]\centering\footnotesize
\caption{Constants and inputs as used in the model. }
\label{tab:num}
\begin{tabular}{@{}p{3.0cm}p{8.9cm}p{3.6cm}@{}}\toprule
quantity & value & source / how fixed\\\midrule
$A_g/2\pi$, $A_e/2\pi$ & 3417.341\,MHz, 407.24\,MHz & Steck\\
$\Gamma/2\pi$ & 5.746\,MHz (2003 revision; now 5.7500(56)\,MHz) & Steck\\
$g_J^{(g)}$, $g_J^{(e)}$, $g_I$ & 2.00233, 0.666, $-9.951\times10^{-4}$ & Steck\\
$d_{\rm red}$ & $3.588\times10^{-29}$\,C\,m & Eq.~\eqref{eq:R}\\
cell & $\varnothing19\times75$\,mm, paraffin-coated, enriched $^{87}$Rb, 20\,$^\circ$C & $N=7.5\times10^{9}$\,cm$^{-3}$\\
$\gamma_w$ & $1.24\times10^{-3}\,\mu$s$^{-1}$ & set to give the measured $\tau_1=650\,\mu$s\\
$\gamma_B$ & $0.96\times10^{-3}\,\mu$s$^{-1}$ & measured $\tau_2\approx250\,\mu$s (coil on)\\
$\gamma_{\rm opt}$ & 0 & narrow-line lasers\\
pump beam & 1.36\,mm FWHM (round equivalent of $1.15\times1.6$\,mm), path 19\,mm, 0.3--8.9\,mW & beam profiler\\
probe beam & 1.45\,mm FWHM, path 75\,mm, 0.29\,mW, continuous, along $\bB$ & beam profiler\\
lines & pump and probe on $F=2\to F'=2$; pump offset by the AOM to the line & experimental setting\\
field & $2\fL=312.7$\,kHz (series of Fig.~\ref{fig:rp}) from the atoms' free decay & data\\
pulses & $2\fL$, duty 1/8, 200 cycles; $\tau_{RF}=215$\,ns, $t_{10\text{--}90}=232$\,ns; 8 segments & measured pulse shape\\
geometry & $\bB\parallel\hat y\parallel$ probe, probe polarised $\hat x$; pump along $\hat z$, polarised $\hat x$ & \\
numerics & 2 chords per beam, $K=3$ slabs, $\approx1250$ velocity classes, $K_{\rm macro}=4$ & \\
\bottomrule
\end{tabular}
\end{table}

\section{Experimental description}
\subsection{Experimental setup}
\begin{figure}[H]
\centering\includegraphics[width=0.95\textwidth]{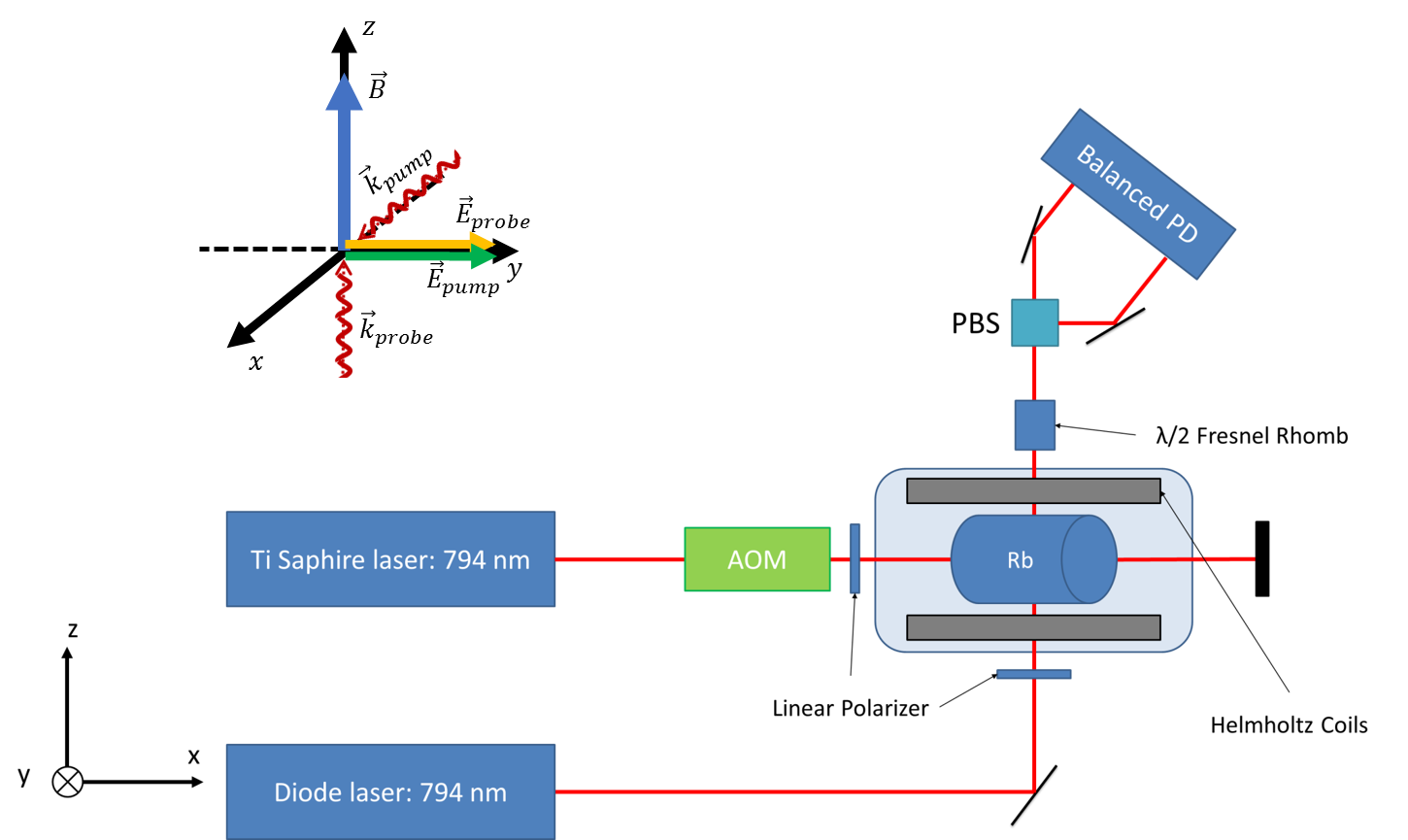}
\caption{Experimental set-up. 
}
\label{fig:Exp_setup}
\end{figure}

The experimental setup is shown in Fig.~\ref{fig:Exp_setup}. Isotopically enriched $^{87}$Rb is kept in a paraffin-coated vapour cell (AHF Analysentechnik TG-ABRB-Q-
RB87) that is 75~mm long and has a diameter of 19~mm.  Three-dimensional Helmholtz coils create a field of 22.3~$\mu$T. An additional coil (anti-Helmholtz configuration) compensates the gradient along the pump beam direction.  A Ti:sapphire laser (M Squared SolsTiS)   passes through an acousto-optic modulator (AA Optoelectronic MT200-A0,5-800 with a MODA200-D51k-34 RF driver) which creates pulses at twice ($2f_L$) or four times ($4f_L$) the Larmor frequency. The Ti:sapphire laser is tuned 200 MHz above the $F=2 \longrightarrow F'=2$ transition of the D$_1$ line to account for the frequency shift of the acousto-optic modulator (AOM). A linear polarizer ensures that the pump light that enters the cell is polarized perpendicular to the magnetic field. A diode laser (Toptica DL100) provides the continuous probe light and is locked to a saturated-absorption peak of the $F=2 \longrightarrow F'=2$ transition of the D$_1$ on a separate vapour cell by means of a feedback controller (Toptica Digilock100). The probe laser also passes through a linear polarizer but with a polarization parallel to the pump beam polarization. Both pump and probe polarizations are perpendicular to the magnetic field. After the cell the probe polarization is rotated with a $\lambda/2$ Fresnel rhomb, and passes through a polarizing beam splitter into a balanced detector (Thorlabs PDB210A/M). The data are recorded by a digital oscilloscope (Rohde \& Schwarz RTM3004). An arbitrary function generator (TTI TG5011) supplied the pulse sequences to the AOM's RF driver. It used a line trigger to synchronize to magnetic field fluctuations that were related to the building's electrical mains. The pump modulation frequency was recalculated between runs based on the measured FID frequency to account for slow drifts in the ambient magnetic field and keep the pump frequency close to the actual Larmor frequency.   

\subsection{Experimental procedure}
\label{sec:procedure}
\begin{figure}[H]
\centering\includegraphics[width=0.95\textwidth]{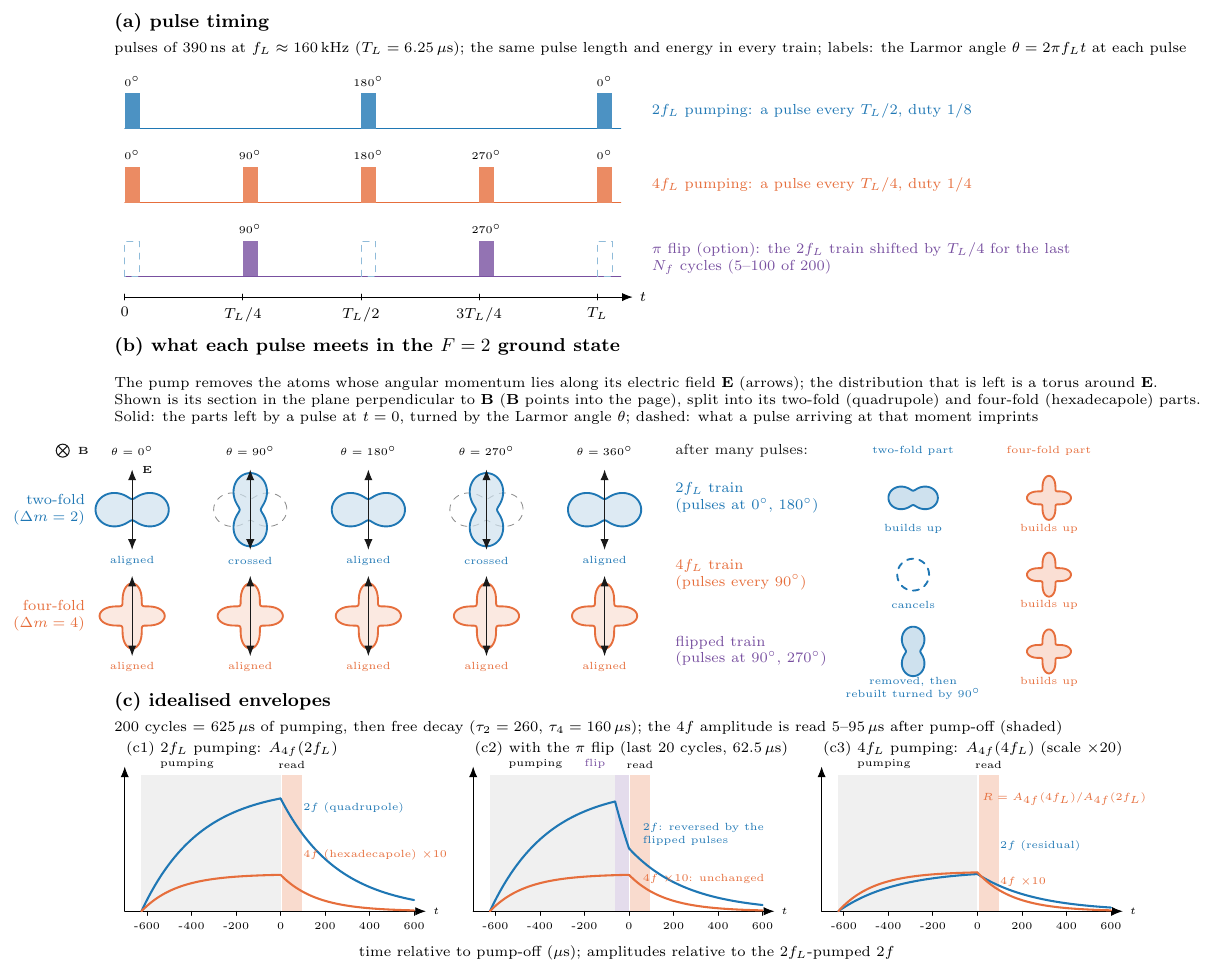}
\caption{(a) The three pulse trains. Pumping at $2\fL$: one pulse every
half Larmor period $T_L/2$. Pumping at $4\fL$: one pulse every $T_L/4$,
with the same pulse length. Phase flip: the $2\fL$ train with its last $n$
cycles shifted by $T_L/4$, i.e.\, by $\pi$ in the phase of the $2\fL$
modulation. The numbers give the angle through which the atoms have
precessed when a pulse arrives.
(b) What each pulse meets in the $F=2$ ground state. The pump light, tuned
to $F=2\to F'=2$, removes the atoms whose angular momentum lies along its
electric field $\mathbf{E}$ (arrows), so that the distribution of angular
momentum left in the ground state is a torus around $\mathbf{E}$. The panel
shows the section of this distribution in the plane perpendicular to the
magnetic field, which points into the page, split into its two-fold part,
the quadrupole (blue), and its four-fold part, the hexadecapole (orange).
The lobes of the two-fold part lie across $\mathbf{E}$: it is the section
of the torus, not a distribution aligned with the field.
Solid: the two parts made by a pulse at $t=0$, after they have precessed
through the angle $\theta$. Dashed: what a pulse arriving at that moment
imprints. A pulse arriving after half a Larmor period finds both parts
aligned with its own imprint and adds to them. A pulse arriving after a
quarter period finds the four-fold part aligned and the two-fold part
crossed. Right: the result after many pulses. The $2\fL$ train builds up
both parts; the $4\fL$ train builds up the four-fold part while its
imprints on the two-fold part cancel; the flipped train removes the stored
two-fold part and rebuilds it turned by $90^\circ$. The lobes are
exaggerated.
(c) Idealised envelopes of the signals at $2\fL$ (quadrupole) and at
$4\fL$ (hexadecapole, $\times10$) during the pumping and the free decay,
for the three trains, with the interval in which the hexadecapole
amplitude is read (5--95\,$\mu$s after the last pulse). In (c2) the
hexadecapole is drawn as it would be if it did not depend on the stored
quadrupole. 
}
\label{fig:seq}
\end{figure}

The atoms are pumped by a pulsed laser and the pulse-repetition rate is tuned to coincide with the recurring orientation of angular momentum during Larmor rotation, taking advantage of the 2-fold symmetry of $\Delta m=2$ coherences and the 4-fold symmetry of $\Delta m=4$ coherences.  Figure~\ref{fig:seq} shows the pulse sequences that are used to prepare the polarization moments, how they interact with the polarization moments that rotate in the magnetic field, and the signals that can be expected. The period is $T_L$, which is $1/f_L$, the inverse of the Larmor frequency. The pulses have the same length in all pulse trains, so that the duty cycle is 1/8 for pumping at $2f_L$ and 1/4 for pumping at $4f_L$. The vapour is pumped at twice the Larmor frequency ($2f_L$) and four times the Larmor frequency ($4f_L$). In some experiments, the $2f_L$ sequence at a certain moment is phase shifted by $T_L/4$ to suppress the quadrupole moment. The reason behind these pulse sequences is explained in Fig.~\ref{fig:seq}(b), which shows the angular momentum distributions of the ground state that correspond to various phases of the pump sequence. When the $F=2 \longrightarrow F'=2$ is pumped by linearly polarised light, atoms with angular momentum parallel to the polarisation vector are pumped out of the ground state, leaving a torus, which, in the projection shown in the figure appears as a dumbbell with two-fold symmetry around the magnetic-field axis. Hence, when it rotates in the magnetic field, it coincides with pump pulses at $2f_L$. Pump pulses at $2f_L$ that are phase shifted by $T_L/4$ suppress this quadrupole because they generate a quadrupole at a different phase that cancels the first. Pump pulses at $4f_L$ can create hexadecapole moment, which has 4-fold symmetry during a single pass through the beam, and do not build up quadrupole moment because the quadrupole moment created by successive pulses has an orthogonal phase. Fig.~\ref{fig:seq}(c) shows schematically the evolution and free induction decay for quadrupole and hexadecapole signals for $2f_L$ pumping (c1), $2f_L$ pumping with phase shift (c2) and $4f_L$ pumping (c3).   

\begin{figure}[H]
\centering\includegraphics[width=0.95\textwidth]{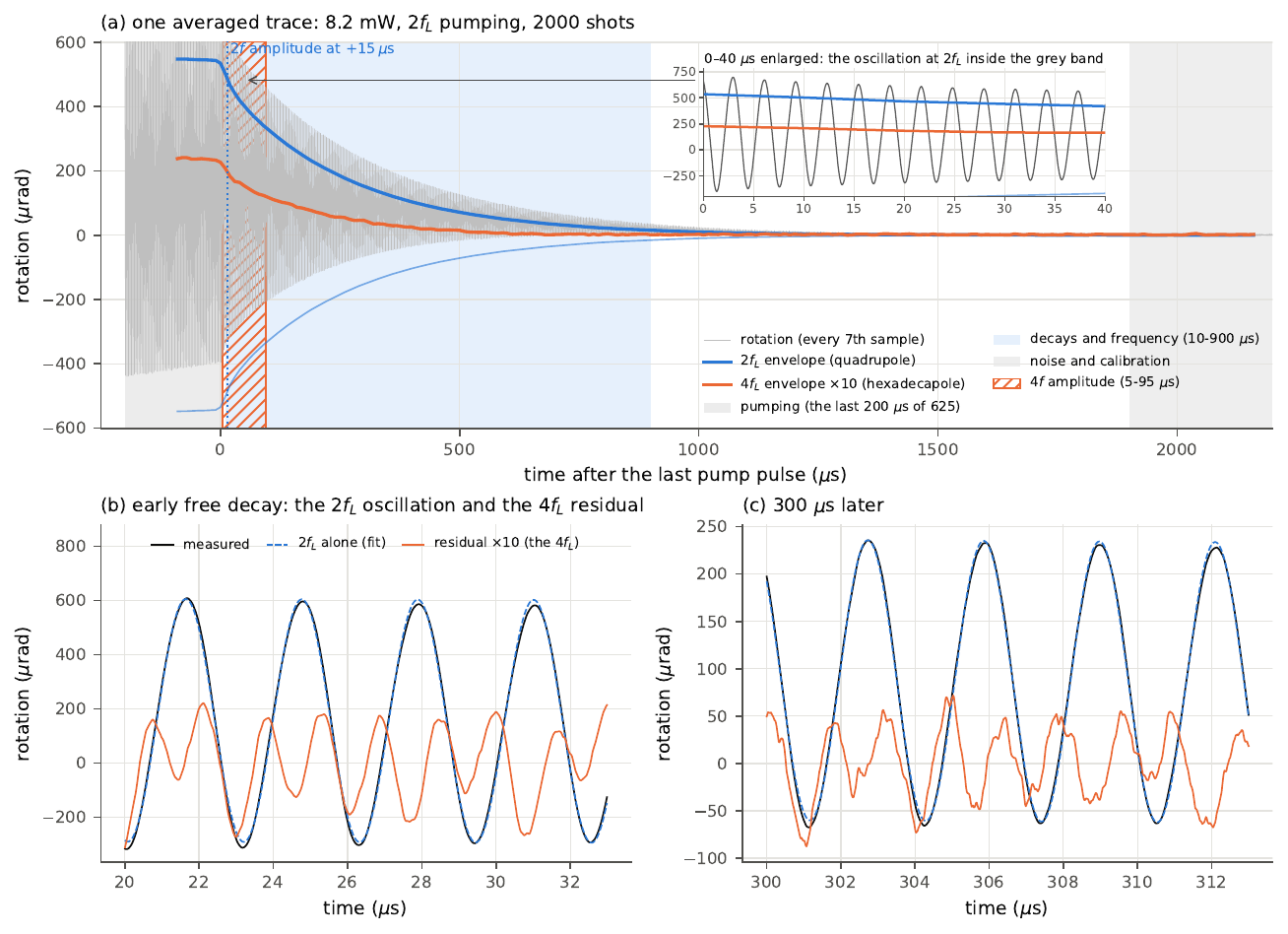}
\caption{Free decay of the rotation signal after the pulse train, and the
extraction of the hexadecapole signal, for one averaged trace (8.2\,mW,
$2\fL$ pumping, 2000 shots). (a) The rotation (grey) with the envelopes of
its components at $2\fL$ (blue, quadrupole) and at $4\fL$ (orange,
hexadecapole, $\times10$). On this time scale the oscillation is not
resolved and fills the grey band; the inset shows its first 40\,$\mu$s.
Shaded: the end of the pumping, the interval in which the hexadecapole
amplitude is read (5--95\,$\mu$s, hatched), the interval used for the decay
times and frequencies (10--900\,$\mu$s), and the interval used for the
noise. (b), (c) The oscillation at 20--33\,$\mu$s and at 300--313\,$\mu$s
(black), the fitted component at $2\fL$ (dashed), and the residual
($\times10$, orange), which is the component at $4\fL$.
}
\label{fig:fid}
\end{figure}

Figure~\ref{fig:fid} shows one averaged rotation trace and how the two
moments are extracted from it. The record begins during the last pump
pulses and runs for 2.2\,ms after the last one. The probe-beam polarization rotation oscillates at
$2\fL$, the precession of the quadrupole, with an amplitude of
484\,$\mu$rad 15\,$\mu$s after the last pulse, and decays with
$\tau_2=261\,\mu$s. The hexadecapole precesses at $4\fL$ and is seen
directly once the $2\fL$ oscillation is fitted and subtracted
(Fig.~\ref{fig:fid}(b), (c)): the residual oscillates at twice the
frequency of the quadrupole and with 3\,\% of the quadrupole's amplitude, 15.6\,$\mu$rad averaged
over 5--95\,$\mu$s, and decays faster, $\tau_4=192\,\mu$s, as a
$\Delta m=4$ coherence under magnetic-field gradient dephasing should, since the dephasing
rate grows with $|\Delta m|$. The amplitudes are obtained with a digital
lock-in at $2\fL$ and $4\fL$ over 20\,$\mu$s windows, the frequencies and
decay times from the envelopes over 10--900\,$\mu$s, and the noise from the
last 300\,$\mu$s, where the atomic signal has died away. The hexadecapole's
frequency is twice the quadrupole's within the fit uncertainty of $\pm14$\,Hz, which corresponds to 0.5\,nT. This uncertainty happens to equal the nonlinear Zeeman splitting $\delta$ at our field, so the comparison confirms that the signal is at $4\fL$, but does not resolve the splitting of the $\Delta m=2$ coherences. Because the two moments are separated by frequency, the hexadecapole
amplitude is measured in the presence of the thirty-fold larger quadrupole
signal, without the phase flip that Acosta \emph{et al.}\ used to suppress
it. In a trace of 1000--8000 shots after $2\fL$ pumping its statistical
uncertainty is 1--2\,\% of the amplitude, i.e.\ the amplitude is 60--130
times the noise. We take the noise from the output of the lock-in at
$3\fL$, where the atoms give no signal, averaged over the same interval as
the amplitude.

Acosta \textit{et al.}\ warned of a false hexadecapole signal: a signal at
$4\fL$ that a nonlinearity of the detection makes from the signal at
$2\fL$. Such a product is proportional to the square of the quadrupole
amplitude and carries twice its phase, as the true hexadecapole signal does
in our data (Sec.~\ref{sec:mechanism}), so it has to be excluded
explicitly. Two properties of the traces exclude it as more than a few per
cent of the $4f$ signal. First, within one trace a product would follow the
square of the $2f$ envelope and decay with half its time constant, about
125\,$\mu$s, whereas the $4f$ signal decays with its own time constant of
about 190\,$\mu$s. The different time constants are due to the magnetic field gradient. Fitting the $4f$ envelope of each $2\fL$-pumped trace
with an exponential plus a freely scaled square of the $2f$ envelope gives a coefficient of the latter that is consistent with zero at both
powers (within 1.7 standard errors at 8.2\,mW and 1.7 at 2.2\,mW), and a
pure product is excluded ($\chi^2=3376$ against 79 for the exponential). Second, the traces taken after $4\fL$ pumping
carry a quadrupole signal of only 1--6\,$\mu$rad, 1.3\,\% of that after
$2\fL$ pumping. A product with the coefficient that would be needed to
explain the $2\fL$-pumped $4f$ signal would then amount to
0.004\,$\mu$rad, against the 0.5--1\,$\mu$rad that are measured. Electronic
pickup of the modulation is excluded as well: with the pump beam blocked
and the modulation running, the signal at $4\fL$ after the pulse train is
$0.13\pm0.08$\,$\mu$rad, against 0.75\,$\mu$rad with the pump.

\section{Results and Discussion}
\subsection{Investigation of the hexadecapole creation mechanism}
\label{sec:mechanism}
\begin{figure}[H]
\includegraphics[width=0.95 \textwidth]{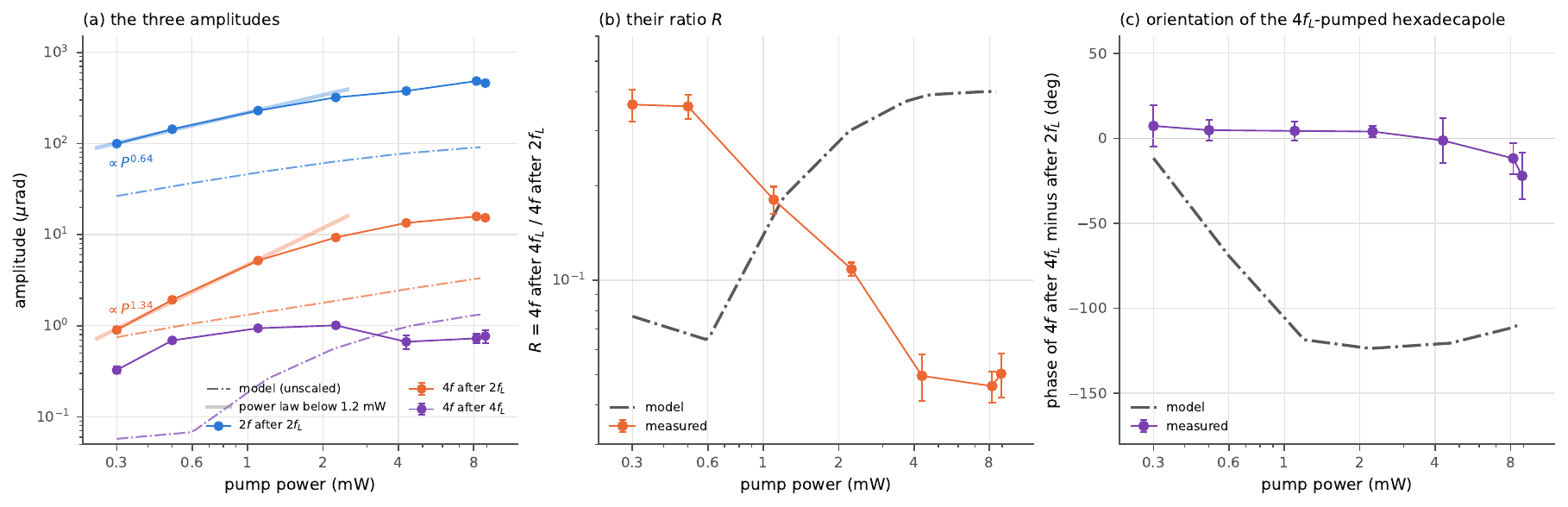}
\caption{Dependence on the pump power, measured in one sitting with
1000--2000 shots per trace; the hexadecapole amplitude is read
5--95\,$\mu$s after the last pulse. (a) The quadrupole amplitude after $2\fL$ pumping (blue), the hexadecapole
amplitude after $2\fL$ pumping (orange) and after $4\fL$ pumping (purple);
thick pale lines: power laws fitted below 1.2\,mW. (b) $R$, the
hexadecapole amplitude after $4\fL$ pumping divided by that after $2\fL$
pumping. (c) The phase of the hexadecapole signal after $4\fL$ pumping
relative to that after $2\fL$ pumping. Dash-dotted: the model, without any scaling factor. Two repeats
of the series are quoted in the text.}
\label{fig:rp}
\end{figure}

A hexadecapole can arise in two ways. It can be created  when two photons are absorbed by an atom during one passage through the pump beam. This process is of second order in the light intensity, and we refer to it as direct creation. Alternatively, it can be promoted from a quadrupole that earlier pulses have created, when an atom carrying that quadrupole returns from the dark region of the cell and meets a later pulse. The $4\fL$ pulse train separates the two scenarios: with four pulses per Larmor period the quadrupole imprints cancel (Fig.~\ref{fig:seq}), and so no quadrupole is stored. As a result, any hexadecapole that appears must have been created by interaction with two photons 
within one passage of the atom through the beam, whereas with the $2\fL$
train both channels contribute. We therefore measured, as a function
of pump power, the quadrupole and hexadecapole amplitudes after $2\fL$
pumping and the hexadecapole amplitude after $4\fL$ pumping
(Fig.~\ref{fig:rp}(a)), the ratio $R$ of the two hexadecapole amplitudes
(Fig.~\ref{fig:rp}(b)), and the phase of the $4\fL$-pumped hexadecapole
relative to the $2\fL$-pumped one (Fig.~\ref{fig:rp}(c)). The model is drawn
as dash-dotted lines without any scaling factor; the measurements are
markers joined by lines to guide the eye.

The measured quadrupole follows the model's power dependence and is four to five times larger than the model's. The hexadecapole pumped at $2\fL$ grows more steeply in the experiment, 
and is proportional to the square of the quadrupole amplitude ($A_{4f}\propto A_{2f}^{2}$) up to a pump power of about 4\,mW. The phase of the hexadecapole signal is locked to twice the phase of the
quadrupole signal. Both properties are expected of a hexadecapole that is of second order in
the process that makes the quadrupole. It is expected for promotion from a
stored quadrupole, and equally for creation within one passage by pulses
that act weakly on the atom; a product of the quadrupole signal in the
detection is excluded (Sec.~\ref{sec:procedure}). 
The model fails to describe the directly pumped hexadecapole. 
In the experiment it levels off at about 1\,$\mu$rad between 1 and 2.4\,mW and falls on either side, and it is in phase with the $2\fL$-pumped one at every power, within the
errors of 3--14$^\circ$ in the series of Fig.~\ref{fig:rp}(c) and within
$5^\circ$ in a later series of single shots in which every shot was tuned to the atoms, after a correction of $14^\circ$ for a known offset of 100\,Hz of the modulation frequency; in the model it
keeps growing, by a factor of 23 over the range, and above 1\,mW it turns by
$-100$ to $-130^\circ$. As a consequence, the measured ratio $R$ falls with the pump power, from
0.36 at 0.3\,mW to 0.05 at 8\,mW, whereas in the model it rises from 0.08
to 0.40. The reason is that the denominator, the hexadecapole made with the
stored quadrupole present, keeps growing, while the numerator, the
hexadecapole made without it, levels off. The fall is a power law, $R\propto P^{-0.69\pm0.02}$, and three independent series agree on the exponent within their uncertainties: that of Fig.~\ref{fig:rp}, one taken at night, and one recorded shot by shot with every shot tuned to the atoms.
$R$ does not depend on the tuning of the probe: with the probe detuned by
up to $\pm300$\,MHz from the line, the quadrupole signal falls to 0.5--0.8
of its value, while $R$ stays at $0.044\pm0.002$ (at 8\,mW); the model
also predicts a change of $R$ of less than 20\,\%.  

These differences have one origin in the model. With the measured beam
size and power, a resonant atom in the model scatters about half of the photons it can scatter in one passage through the beam already at 0.03\,mW, and nearly all of them above 0.3\,mW. Its hexadecapole is therefore made almost entirely
(more than 90\,\%) within one passage through the beam, with the turned phase
that strong pumping within one passage produces, and the signals grow with
the power only because a larger share of the velocity distribution is
pumped (4\,\% at 0.3\,mW, 19\,\% at 8.5\,mW). The atoms in the experiment behave differently;
we return to this in Sec.~\ref{sec:discussion}.

\begin{figure}[H]
\centering\includegraphics[width=\textwidth]{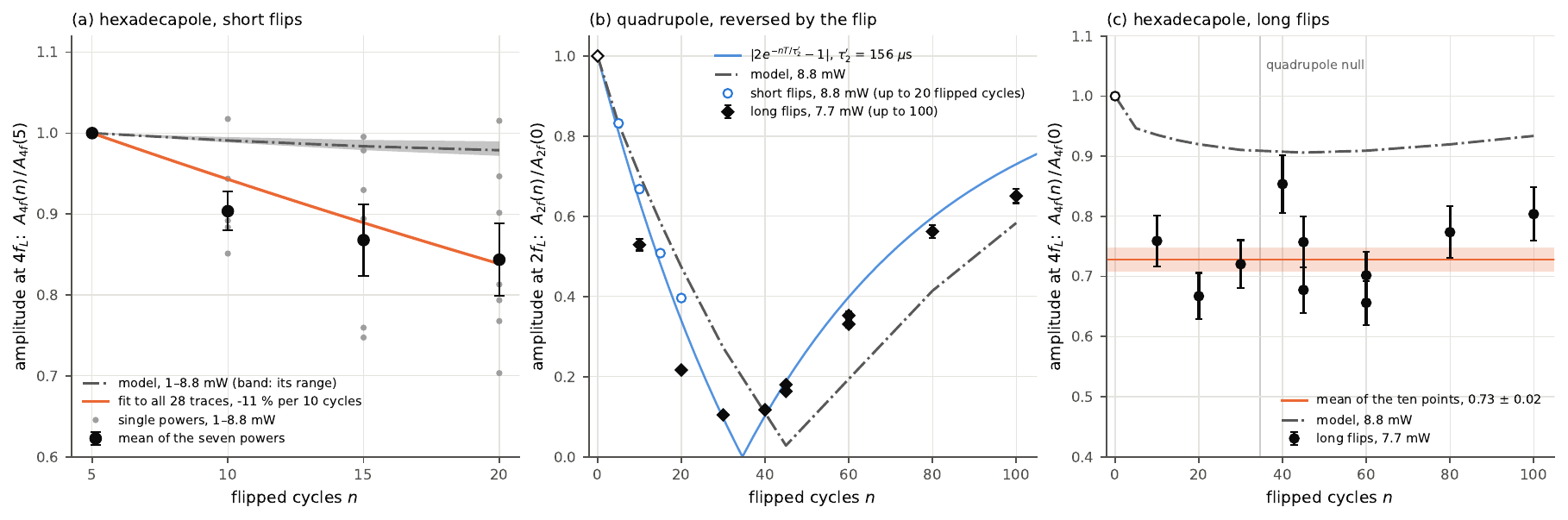}
\caption{The signals through the phase flip. Two series were measured:
short flips, with 5 to 20 flipped cycles at seven pump powers from 1 to
8.8\,mW, and long flips, with up to 100 flipped cycles at 7.7\,mW.
$A_{2f}(n)$ and $A_{4f}(n)$ are the amplitudes of the oscillation of the
rotation signal at $2\fL$ and at $4\fL$ after $n$ flipped cycles, as the
digital lock-in gives them; they are proportional to the size of the
quadrupole and of the hexadecapole moment that the probe reads.
(a) Short flips: the hexadecapole amplitude relative to its value after 5
flipped cycles. Grey points: the single powers; black points: their
weighted mean with its standard error; line: a fit to all 28 traces; band:
the range of the model between 1 and 8.8\,mW. (b) The quadrupole amplitude
relative to its value without a flip, for the long flips (diamonds) and for
the short flips at 8.8\,mW (circles). The flipped pulses remove the stored
quadrupole and rebuild it with the opposite sign. Blue line:
$|2e^{-nT/\tau_2'}-1|$ with $\tau_2'=156\,\mu$s, where $T$ is the length of
a cycle; dash-dotted: the model. (c) Long flips: the hexadecapole amplitude
relative to a trace without a flip recorded next to each trace. Line and
band: the mean of the ten points, $0.73\pm0.02$; vertical line: the number
of flipped cycles at which the quadrupole passes through zero;
dash-dotted: the model.}
\label{fig:flip}
\end{figure}

A second way to probe how the hexadecapole is created is to follow a long
train of pump pulses by $n$ further pulses shifted by a quarter of the
Larmor period, i.e.\ by $\pi$ in the phase of the $2\fL$ drive
(Fig.~\ref{fig:seq}), and to measure the quadrupole and hexadecapole
amplitudes as a function of $n$. A shifted pulse imprints the quadrupole
with its transverse component in an orthogonal direction, so the flipped train drives the stored transverse quadrupole
through zero and rebuilds it with the opposite sign, whereas its imprint on
the hexadecapole, which has four-fold symmetry, is unchanged: a directly
created hexadecapole keeps growing through the flip. If promotion is
significant, the hexadecapole must nevertheless suffer, because its source,
the stored quadrupole, passes through zero. The results are shown in Fig.~\ref{fig:flip}. Two series were measured.
In the first (short flips), 5 to 20 flipped cycles were applied at seven
pump powers between 1 and 8.8\,mW, and the hexadecapole amplitude is
given relative to its value after 5 flipped cycles. In the mean of the
seven powers it falls to $0.84\pm0.05$ at 20 flipped cycles
(Fig.~\ref{fig:flip}(a)). The single powers scatter around this mean
without a trend in power; the scatter comes from the tuning of the
modulation frequency to the atoms, to which the hexadecapole amplitude is
sensitive. In the model the hexadecapole retains 97--99\,\% of its value after 5 flipped cycles at every
power. Figure~\ref{fig:flip}(b) shows what the flip does to the
quadrupole: its amplitude falls, passes through zero near 35 flipped
cycles and is rebuilt with the opposite sign. The model describes this
turn-over rather well (its null is at 45 flipped cycles).
In the second series (long flips), up to 100 flipped cycles were applied
at 7.7\,mW, and each trace is referred to a trace without a flip that was
recorded next to it (Fig.~\ref{fig:flip}(c)). The hexadecapole falls to
$0.73\pm0.02$ of its no-flip value within 10--20 flipped cycles and stays
there: a constant loss of 27\,\% describes the ten points as well as any shape we tried. The points scatter around it by more than their statistical errors ($\chi^2/\nu=2.3$ for $\nu=9$ degrees of freedom), and the uncertainty of the mean is enlarged accordingly. If the lost part
were promoted from the stored quadrupole, it should come back once the
flipped pulses have rebuilt the quadrupole with the opposite sign. The data
give $0.71\pm0.02$ at 20--60 flipped cycles and $0.79\pm0.03$ at 80--100,
a recovery of two standard deviations, which we do not regard as
established. A repeat at 2.1\,mW gives a loss of $17\pm4$\,\%. The model
loses 5--9\,\% of its value without a flip at both powers.

What the flips establish is therefore that a quarter to 30\,\% of the
hexadecapole at 8\,mW, and about a sixth at 2\,mW, depends on the stored
quadrupole, where the model has 5--9\,\%. The number of atoms that return
to the beam would allow such a share. An atom enters the region in which
the pump saturates a resonant atom, a cylinder of about 1.5 beam radii
($1/e^2$), every 1.5\,ms on average, and trajectories in the cell show
that about 20\,\% of the entering atoms, weighted with the decay of the quadrupole since they left this region, return from an earlier passage. But the velocity of an atom is drawn anew at
every wall collision, and a passage through the narrow-line pump beam acts
only on the resonant part of the velocity distribution, 7\,\% of it at 1.2\,mW and 19\,\% at 8.5\,mW. Only a few per cent of the atoms that are
pumped in a passage therefore carry a quadrupole from an earlier one,
which is the model's figure. A share of 17--30\,\% requires that a passage
acts on most of the velocity distribution, or that the atoms are also
pumped outside the measured beam.

\subsection{Sensitivity of practical magnetometers}
We evaluate the expected performance of this technique for a practical magnetometer based on our measured results and based on expected sensitivity in the absence of the field gradient and for lower probe power. Let us assume that we measure the frequency of the quadrupole or hexadecapole moment in optical rotation. We then evaluate the sensitivity as the Cram\'er--Rao bound~\cite{Kay:1993,Gemmel:2010} on the precession frequency of a damped oscillation $A e^{-t/\tau}\cos\omega t$ in
white noise of single-shot density $\rho$, $\sigma_\omega=2\sqrt2\,\rho/(A\tau^{3/2})$
per record when the phase is fitted together with the frequency, with 14.0\,Hz/nT for the $\Delta m=2$ (quadrupole) signal and 28.0\,Hz/nT for
$\Delta m=4$ (hexadecapole) signal, per $\sqrt{\rm Hz}$ at the repetition time.
Since the quadrupole $2\fL$ signal is stronger than the hexadecapole $4\fL$ signal, the quadrupole has a better sensitivity. However, it is subject to the NLZ, which leads to a heading error of up to about 1~nT under the experimental conditions. The heading error would be up to about 5~nT at the earth's magnetic field. Hence, while the hexadecapole signal is less sensitive, its sensitivity is sufficient to improve on the heading error faced by the quadrupole signal. At the bound of 510\,pT/$\sqrt{\rm Hz}$, a field change of 1\,nT is resolved after about 0.3\,s of averaging. This is a projection: the frequencies of the single shots of this work scatter by about 2\,nT, three to four times their Cram\'er--Rao bound, because the ambient field fluctuates. It can be used for periodic heading calibrations. 

\begin{table}[H]\centering\footnotesize
\caption{Projected Cram\'er--Rao magnetic-field sensitivity.
}
\label{tab:sens}
\setlength{\tabcolsep}{4.8pt}
\begin{tabular}{@{}lcccc@{}}
\toprule
case & $\tau_2$, $\tau_4$ [$\mu$s] & $A_{2f}$, $A_{4f}$ [$\mu$rad] & $2f$ [pT/$\sqrt{\rm Hz}$] & $4f$ [pT/$\sqrt{\rm Hz}$]\\
\midrule
measured, 1.1\,mW pump & 251, 195 & 244, 6.6 & 57 & 1510\\
measured, 8.2\,mW pump & 261, 192 & 513, 20 & 25 & 510\\
model, 8.5\,mW, no gradient (shielded or compensated) & 473, 620 & 781, 48 & 5.8 & 35\\
model, no gradient, weak probe (0.03\,mW) & 709, 756 & 3130, 47 & 2.8 & 89\\
\bottomrule
\end{tabular}
\end{table}

\begin{figure}[H]
\centering\includegraphics[width=0.62\textwidth]{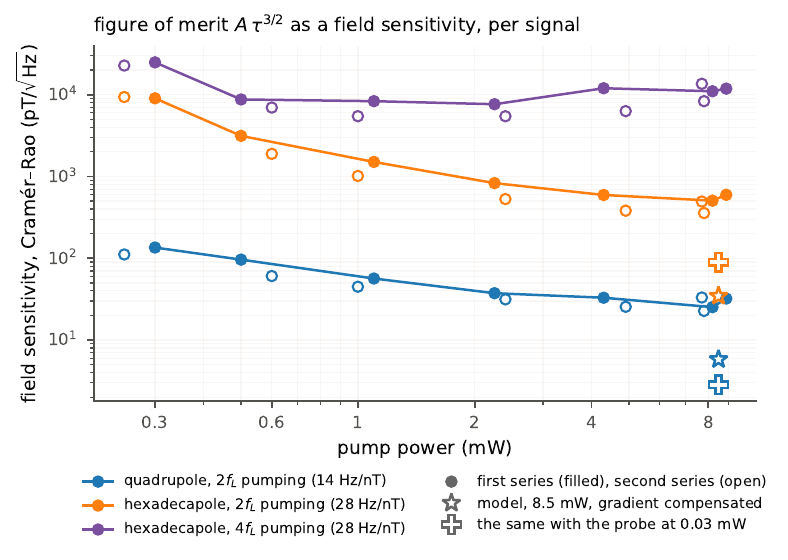}
\caption{The figure of merit of each signal as a field sensitivity against pump
power. Filled markers: the series of Fig.~\ref{fig:rp}; open markers: a
second series, taken at night.
}
\label{fig:fom}
\end{figure}

Figure~\ref{fig:fom} shows the Cram\'er--Rao bound of Table~\ref{tab:sens} evaluated for every power of Fig.~\ref{fig:rp}, with the amplitudes at pump-off (the windowed $2f$ and $4f$ extrapolated with the trace's decay), the measured decay times, a common noise density of 32\,nrad/$\sqrt{\rm Hz}$ per shot and the repetition time of the record. For the probe at 0.03\,mW the noise density is raised by $\sqrt{0.29/0.03}$, as shot noise requires. For the model without the gradient, whose signals decay more slowly, the repetition time is taken as 0.64\,ms plus three decay times.  The $4\fL$-pumped
hexadecapole uses the decay time of the $2\fL$-pumped one at the same power (its own is not resolved at 1\,$\mu$rad); where that decay is not resolved either (0.3\,mW), 190\,$\mu$s is used. The two open markers at 8.5\,mW are the separate optimisation of Table~\ref{tab:sens}: the model without the field gradient (stars) and, on top of that, with the probe at 0.03\,mW (plus signs),
for the quadrupole (blue) and the $2\fL$-pumped hexadecapole (orange).

\subsection{Discussion: Comparison of experiment and model}
\label{sec:discussion}
\paragraph{What the measurements show.} 
We can learn several things just from the measurements without relying on the model. First, although the quadrupole signal is about thirty times stronger than the hexadecapole signal, we can separate the latter from the former by frequency alone. 
It is not a false signal potentially introduced by the detection scheme (Sec.~\ref{sec:procedure}).
Second, the amplitude of the hexadecapole made by $2\fL$ pumping follows the square of the quadrupole amplitude up to 4\,mW, i.e., it is of second order in the quadrupole; in the pump power it grows as $P^{1.3}$ below 1\,mW, where the quadrupole grows as $P^{0.6}$. Moreover, its phase is twice the quadrupole phase, meaning it is an independent signal. However, when hexadecapole is made by $4\fL$ pumping, i.e., not from a stored quadrupole, it is a weak copy of the quadrupole signal and has the same phase at every power, to within $5^\circ$. Its amplitude levels off near 1\,mW, and its share $R$ falls from 0.36 at 0.3\,mW to 0.05 at 8\,mW, following a power law $P^{-0.69\pm0.02}$. When we now apply a phase-shifted pulse train, 17\,\% of the hexadecapole is removed at 2\,mW and 27\,\% at 8\,mW. That is an indication, straight from the experimental data, that the hexadecapole that was created depends on the quadrupole carried by the atoms, and even more so at higher pump powers. We cannot definitively confirm Acosta \textit{et al.}'s hypothesis that this dependence takes the form of a promotion in a later passage through the beam of a quadrupole stored in an earlier one. If so, the hexadecapole amplitude would recover as the number of phase-flipped pulses grows. We do see such a recovery, but only at two standard deviations. 

\paragraph{What the model reproduces, and what it does not.} 
The model parameters are all based on measurements rather than fitted parameters. With that, the power dependence of the quadrupole amplitude is reproduced, with the measured amplitude four to five times the model's. The suppression of the quadrupole by phase-shifted pulses is also reproduced. However, in other aspects, it performs more poorly, especially with regard to quantities that are related to how the hexadecapole moment is produced. The modelled ratio of $4\fL$-produced hexadecapole to $2\fL$-produced hexadecapole $R$ rises with power, from 0.08 to 0.40, whereas the measured $R$ falls. The modelled $4\fL$-pumped hexadecapole has a $-100^\circ$ to $-130^\circ$ phase offset as compared to the $2\fL$ phase, whereas in the experiment both were in phase. The $2\fL$-pumped hexadecapole grows as $P^{0.5}$ below 1\,mW, where the measured one grows as $P^{1.3}$. Finally, after the phase-shift, the modelled hexadecapole amplitude shrinks by 5--9\,\%, as compared to 17--30\,\% in the experiment.

\paragraph{One reading of the discrepancies.} All aforementioned discrepancies have
the same direction. In the model, with the measured beam size and power, a
resonant atom is saturated within one passage through the beam above about 0.3\,mW. Its
hexadecapole is then made within one passage through the beam, by pulses
that act strongly, and such a hexadecapole does not depend on a stored
quadrupole, grows slowly with the power, and is turned in phase. The cell
behaves as if a single passage acted weakly on an atom, and on
most of the velocity distribution instead of its resonant part: the
hexadecapole stays of second order up to 4\,mW, and the part that depends
on the stored quadrupole is two to five times the model's, although
atoms return to the beam often enough to supply it
(Sec.~\ref{sec:mechanism}).
The model's equations contain both ways of making the hexadecapole. What
does not agree with the experiment is the number and the strength of the pumping
events that the measured beam provides.

\paragraph{What would decide.} 
Further study is required to confirm the above reading. (i)~We could modify the pulse strength at fixed average power, i.e., pulses that are twice as long but at half the peak power. In a cell in which each passage acts weakly, as in the above hypothesis, there should be no change in $R$, whereas in the model it rises from 0.40 to 0.55. (ii)~We could expand the pump beam at constant power, thus lowering the intensity and increasing the fraction of the cell that is pumped. (iii)~We could image the fluorescence with a calibrated geometry to show directly if atoms are pumped only in the beam or in the whole vapour. (iv) We could measure $R$ and the hexadecapole loss after phase-flipped pulsing as a function of lifetime, which we can modify using the gradient coil or even switching to an uncoated cell. The model could be improved by including light scattering from the walls and by attempting a Monte Carlo simulation that follows atoms with their velocities between the beam and the walls. 
However, all of these further steps are technically demanding and require substantial additional effort or time. 

\section{Conclusions}
Higher-order atomic coherences described by quadrupole and hexadecapole moments of the density matrix can be used to measure the magnetic field. We have determined that,  
at a pump power of 8.2\,mW the measured signals give a Cram\'er--Rao bound on the field sensitivity of 25\,pT/$\sqrt{\mathrm{Hz}}$ for the quadrupole signal and 510\,pT/$\sqrt{\mathrm{Hz}}$ for the hexadecapole signal; without the field gradient the model projects 5.8 and 35\,pT/$\sqrt{\mathrm{Hz}}$. The quadrupole signal is the more sensitive, however, it is subject to a heading error on the order of nanoteslas. The hexadecapole signal, free of the heading error caused by the nonlinear Zeeman effect and projected to resolve field changes smaller than the heading error within a second of averaging, can serve to calibrate it.

We measured how the hexadecapole moment of the $F=2$ ground state of
$^{87}$Rb is created in an unshielded, paraffin-coated cell, by comparing
pumping at twice and at four times the Larmor frequency and by reversing
the stored quadrupole with a phase flip of the pulse train. The
hexadecapole is of second order in the quadrupole and phase-locked to it.
The hexadecapole that is made without a stored quadrupole 
levels off near 1\,mW, so that its share falls with the power, and it has the same phase.
Reversing the stored quadrupole removes a sixth of the hexadecapole at
2\,mW and a quarter to 30\,\% at 8\,mW. A product of the quadrupole signal
in the detection, the false hexadecapole of Acosta \textit{et al.}, is
excluded, so the hexadecapole amplitude can be taken from the rotation signal directly, without the phase flips proposed in~\cite{Acosta:2008}. A density-matrix model with the measured beam and no fitted
parameter reproduces the time dependence of the quadrupole signal, though not its absolute size, and it does not reproduce these observables: in it a single passage through the beam saturates a resonant atom, and the hexadecapole is made within
one passage through the beam, and depends little on the stored
quadrupole: the flip removes 5--9\,\% of it. The cell behaves as if a single passage acted weakly, and on most of the
velocity distribution. Atoms return to the pump beam often enough to
supply most of the measured 17--30\,\%, but in the model a passage pumps only the
resonant velocity classes, and promotion by returning atoms stays at
5--9\,\%. We could not identify what makes the
difference, and we suggested some measurements that would
(Sec.~\ref{sec:discussion}).

\section*{Acknowledgements}
We acknowledge support from the Latvian Council of Science, project
``Novel approach to improving accuracy and sensitivity of atomic Rb
magnetometers'', project No.~lzp-2023/1-0173. The purchase of the
M~Squared Ti:sapphire laser was made possible by the University of Latvia
Foundation through a donation from MikroTik under the project ``Replacement
of tuneable infrared laser infrastructure'', project code~2332.

The model code, the scripts for the data analysis, and parts of the text and
figures were prepared with the assistance of Claude Code (Anthropic). The
authors have reviewed this material and take full responsibility for the
content of the paper.

\bibliographystyle{unsrt}
\bibliography{references}

\end{document}